\documentclass[conference]{IEEEtran}

\usepackage{tikz}
\usepackage{amsmath}
\usepackage{booktabs}  % 画三线表
\usepackage{makecell}  % 单元格内换行
\usepackage{tabularx}  % 自动计算宽度的表格
\usepackage[table]{xcolor} % 颜色支持
\usepackage{multirow}
\usepackage{threeparttable}
\usepackage[caption=false,font=footnotesize]{subfig}
\usepackage{url}

\ifCLASSINFOpdf
\else
\fi
\begin{document}
%
% paper title
% Titles are generally capitalized except for words such as a, an, and, as,
% at, but, by, for, in, nor, of, on, or, the, to and up, which are usually
% not capitalized unless they are the first or last word of the title.
% Linebreaks \\ can be used within to get better formatting as desired.
% Do not put math or special symbols in the title.
\title{HIFI: Revealing ROV Enforcement Heterogeneity across Ingress Groups}

\author{
\IEEEauthorblockN{
Letong Sun\IEEEauthorrefmark{1},
Xingang Shi\IEEEauthorrefmark{1}\IEEEauthorrefmark{3},
Wenqi Chen\IEEEauthorrefmark{2},
Fengyan Han\IEEEauthorrefmark{2},
Jiangyu Feng\IEEEauthorrefmark{1},
Zhaozhen Wang\IEEEauthorrefmark{1},
\\
Xia Yin\IEEEauthorrefmark{1},
Zhiliang Wang\IEEEauthorrefmark{1},
Han Zhang\IEEEauthorrefmark{1}
}
\IEEEauthorblockA{
\IEEEauthorrefmark{1}Tsinghua University
\quad
\IEEEauthorrefmark{2}Zhongguancun Laboratory
\quad
\IEEEauthorrefmark{3}Corresponding Author
}
}

% use for special paper notices
%\IEEEspecialpapernotice{(Invited Paper)}

% \IEEEoverridecommandlockouts
% \makeatletter\def\@IEEEpubidpullup{6.5\baselineskip}\makeatother
% \IEEEpubid{\parbox{\columnwidth}{
% 		Network and Distributed System Security (NDSS) Symposium 2027\\
% 		22--26 March 2027, Seoul, Republic of Korea\\
% 		ISBN 978-1-970672-09-1\\  
% 		https://dx.doi.org/10.14722/ndss.2027.242970\\
% 		www.ndss-symposium.org
% }
% \hspace{\columnsep}\makebox[\columnwidth]{}}

% make the title area
\maketitle

% As a general rule, do not put math, special symbols or citations
% in the abstract

\begin{abstract}
RPKI aims to mitigate route hijacking, yet its effectiveness remains unclear because ROV deployment is not well understood. Existing inference methods often assume uniform filtering within an Autonomous System (AS), overlooking the reality that ROV policies can be heterogeneous across different ingresses. Extending ROV inference to finer intra-AS granularity is challenging: it requires diverse ingress observations and robust inference against routing ambiguity and sparse or conflicting evidence.

We present HIFI, a framework for reliable fine-grained ROV inference across ingress groups within an AS. HIFI transforms diverse path observations into topology-constrained filtering evidence that substantially reduces routing ambiguity and employs an error-tolerant Boolean tomography model to reliably identify enforcing IGs. HIFI resolves IG-level ROV states across 2,668 ASes and identifies 104 partial-ROV ASes, showing that intra-AS ROV heterogeneity is not an isolated phenomenon. Comparisons with external measurements show favorable overall consistency, while apparent AS-level conflicts are compatible with heterogeneous enforcement across different IGs. We further uncover prominent heterogeneity patterns, with operator feedback providing deeper insight into their operational causes. Finally, IG-level simulations show that the identified IG-level enforcement gaps in these 104 ASes can substantially increase global invalid-route propagation, demonstrating that ROV security depends not only on which ASes deploy it, but also on where enforcement gaps remain within them.
\end{abstract}

% no keywords

% For peer review papers, you can put extra information on the cover
% page as needed:
% \ifCLASSOPTIONpeerreview
% \begin{center} \bfseries EDICS Category: 3-BBND \end{center}
% \fi
%
% For peerreview papers, this IEEEtran command inserts a page break and
% creates the second title. It will be ignored for other modes.
\IEEEpeerreviewmaketitle

\section{Introduction}

The Internet's interdomain routing system remains vulnerable to origin hijacks because the Border Gateway Protocol (BGP) does not authenticate route origins. The Resource Public Key Infrastructure (RPKI) enables prefix holders to authorize route origins through Route Origin Authorizations (ROAs), allowing networks to perform Route Origin Validation (ROV) and reject RPKI-invalid announcements. Yet ROV enforcement cannot be directly observed, and existing studies predominantly characterize deployment at the AS level, assigning each AS a single enforcement status~\cite{ref-ndss22, ref-ndss17, ref-pam20, ref-ccr17, ref-tma21, ref-dsn18, ref-usenix23}. This abstraction can obscure heterogeneous deployment: an AS may filter invalid routes learned from some neighbors while accepting them from others, causing partially protected ASes to appear uniformly enforcing and security analyses to overestimate their ability to contain invalid announcements~\cite{ref-ndss26, ref-isncc24}. Prior studies have reported that networks may apply different filtering policies according to whether routes are learned from customers, peers, or providers~\cite{ref-pam20, ref-usenix23, ref-ndss24}, but the resulting deployment patterns and their security implications have not been systematically characterized.

In this paper, we study ROV deployment across relationship-based ingress groups (IGs) within an AS, grouping observations according to whether routes are learned from providers, peers, or customers while keeping identifiable AS--IXP contexts separate. Although enforcement may still vary among individual sessions within
an IG, we use each IG as an AS-specific logical category that captures
operationally meaningful differences among ingress relationships.
We do not attempt inference at the individual router, interface,
session, or PoP level, because the available evidence is too fragmented
to support reliable Internet-scale inference at those granularities.

Inferring ROV deployment at IG granularity poses two fundamental challenges. First, measurements must observe routes entering the same AS through diverse IGs, since repeated observations of one IG provide little information about enforcement at others. Second, the evidence used to identify ROV filtering must distinguish genuine filtering from similar behavior caused by unrelated routing policies. Both challenges are amplified by finer-grained inference, which divides observations among more inference units and makes sparse, noisy, or conflicting evidence more consequential; without sufficient ingress diversity and reliable filtering evidence, apparent differences across IGs may reflect measurement artifacts rather than genuine deployment heterogeneity.

To address these challenges, we present HIFI (Heterogeneity-aware Ingress-group Filtering Inference), a framework that enables reliable IG-level ROV inference and reveals intra-AS enforcement heterogeneity. Our main contributions are as follows:

(1) \textbf{Enabling reliable ROV inference at the IG granularity.} HIFI moves beyond assigning a single enforcement label to an entire AS by inferring ROV separately for routes received from providers, peers, and customers, while also distinguishing IXP route-server contexts. HIFI leverages in-the-wild invalid announcements to observe routes entering the same AS through diverse IGs, providing the path diversity needed for such fine-grained inference. Methodologically, HIFI develops a topology-constrained mechanism for identifying ROV filtering that substantially mitigates ambiguity from Prefix-Specific Routing (PSR), and introduces an error-tolerant Boolean tomography model that mitigates the attribution masking of the conventional Path-Or model, allowing enforcing IGs that co-occur along filtering paths to be recovered. (§\ref{sec-methodology}--§\ref{sec:model-evaluation}).

(2) \textbf{Revealing distinct operational patterns of partial ROV deployment.} HIFI identifies 104 partial-ROV ASes, each with at least one IG inferred as enforcing ROV and another inferred as not enforcing ROV. These ASes exhibit two prominent patterns: customer-related enforcement differences are strongly asymmetric toward non-enforcement on customer IGs, whereas opposing states between provider and peer IGs are nearly balanced. Operator feedback shows that these differences can result from deliberate customer-specific policies, incremental deployment, or unintended configuration inconsistencies, including an enforcement gap previously unknown to the operator (§\ref{sec:partial-deployment}).

(3) \textbf{Exposing the Internet-scale security impact of localized ROV enforcement gaps.} We quantify how the enforcement gaps identified by HIFI affect invalid-route propagation by comparing the inferred partial deployment with an otherwise identical model in which these gaps are removed. Although such heterogeneity is identified in only 104 partial-ROV ASes, the resulting gaps substantially increase global invalid-route propagation. Notably, Customer-facing exemptions—the most prominent directional form of partial deployment we observe—have substantially greater propagation impact than Peer- and Provider-facing gaps, revealing the security cost of an operational choice intended to preserve customer connectivity. (§\ref{sec-simulation}).

To facilitate reproducibility and further research, we make HIFI's source code, measurement datasets, and inference results publicly available.

\section{Background}\label{sec-background}
\subsection{Overview of RPKI}

%In BGP, ASes announce prefixes to neighbors via update messages that propagate hop-by-hop across the Internet. However, BGP lacks built-in authentication. Consequently, an AS can forge updates by falsely claiming prefix ownership (prefix hijacking) or asserting a fake presence on a path (path hijacking).

In RPKI, ASes register prefix ownership via Route Origin Authorizations (ROAs)—digitally signed objects certified by Regional Internet Registries (RIRs). An ROA specifies an ASN $A$, a prefix $p$, and a max-length $L$, authorizing $A$ to announce prefixes within $p$ with length up to $L$. Upon receiving a BGP update, a router validates it as \emph{valid} (matches a covering ROA), \emph{invalid} (conflicts with all ROAs covering the prefix), or \emph{unknown} (no covering ROA). Routers can then filter invalid announcements, a mechanism known as Route Origin Validation (ROV).

\subsection{Existing Work on ROV Measurement}

Unlike publicly visible ROAs, ROV enforcement must be inferred indirectly from routing behavior. Existing studies have explored both in-the-wild and controlled approaches based on control-plane paths, traceroutes, and end-to-end reachability.

Early in-the-wild approaches compare routes toward valid and invalid prefixes. Gilad et al.~\cite{ref-ndss17} inferred ROV filtering from path differences between prefixes originated by the same AS, while Chen et al.~\cite{ref-ndss22} combined traceroutes with probabilistic network tomography to localize enforcement. Other studies infer ROV from invalid-route propagation in BGP data~\cite{ref-pam20}, differences between valid and invalid routing graphs~\cite{ref-iscc24}, or end-host reachability using side channels~\cite{ref-imc23}.

Controlled measurements instead manipulate the RPKI validity of self-managed prefixes to reduce uncertainty from unrelated routing policies. Reuter et al.~\cite{ref-ccr17} introduced this methodology, followed by larger-scale data-plane measurements~\cite{ref-tma21}. Hlavacek et al.~\cite{ref-dsn18,ref-usenix23} combined controlled control- and data-plane measurements. Other controlled approaches evaluate ROV protection through end-to-end reachability~\cite{ref-nlnlog19,ref-huston20}. More recently, RScope~\cite{ref-ndss26} selectively changes prefix validity for individual Relying Party servers to identify ROV deployment and dependencies.

Beyond identifying enforcement, Qin et al.~\cite{ref-ndss24} surveyed network operators and reported that some networks apply relationship-dependent ROV filtering policies.

\subsection{Suitability of Existing ROV Measurements for IG-Level Inference}

Existing methods generally assume uniform deployment within an AS and operate at the AS level. We examine three major, potentially overlapping measurement designs and their suitability for IG-level inference.

\textbf{(1) Controlled Measurements.}
Controlled measurements~\cite{ref-ccr17, ref-tma21, ref-dsn18, ref-usenix23, ref-nlnlog19, ref-huston20, ref-ndss26} actively announce self-managed prefixes and manipulate their RPKI validity. While this control can reduce ambiguity from unrelated prefix-specific routing policies, controlled prefixes are typically announced from a limited number of network locations. Therefore, routes toward a target AS may traverse only a limited subset of its IGs, often providing insufficient within-AS path diversity for comparing enforcement across different IGs.

\textbf{(2) In-the-wild Measurements.}
In-the-wild measurements~\cite{ref-ndss22, ref-ndss17, ref-pam20}, by contrast, leverage announcements originating from many networks at diverse topological locations. This diversity provides substantially more opportunities to observe routes entering the same AS through different IGs, making such data particularly suitable for fine-grained inference. However, these observations are more susceptible to unrelated routing policies, particularly Prefix-Specific Routing (PSR), which can mimic routing differences caused by ROV filtering. This problem becomes more pronounced at the IG level: observations associated with an AS are further divided among multiple IGs, leaving less evidence for each inference unit and increasing the influence of noisy or conflicting observations. Consequently, PSR and other measurement inconsistencies may create apparent differences among IGs and lead to spurious conclusions.

\textbf{(3) End-to-End Reachability Measurements.}
Orthogonal to the announcement scheme, some methods infer ROV behavior from end-to-end reachability~\cite{ref-nlnlog19, ref-huston20, ref-imc23, ref-ndss26}. Such measurements can determine whether an invalid announcement remains reachable from a measurement point, but reachability alone generally does not reveal where along the path filtering occurs. Thus, even measurements covering many source ASes provide limited information for attributing enforcement to a particular AS or IG. Fine-grained localization instead requires path-level observations that reveal how routes traverse individual ASes and their IGs.

Overall, reliable IG-level ROV inference requires diverse ingress observations, explicit path information, and inference mechanisms robust to routing ambiguity and measurement noise.

\section{Methodological Design}\label{sec-methodology}

% \begin{figure*}[t]
% \centering
% \includegraphics[width=\linewidth]{pics/hifi_framework_v3_flat480.pdf}
% \caption{The framework of HIFI.}
% \label{fig-framework}
% \end{figure*}

HIFI is designed to enable reliable ROV inference at the IG level. Achieving this requires two capabilities: observing routes that traverse diverse IGs and constructing reliable evidence that distinguishes ROV filtering from similar routing behavior caused by unrelated policies. This section presents the inference principles behind HIFI: how it identifies hidden filtering paths and how it supports enforcement inference at the IG level. %Fig.~\ref{fig-framework} depicts the framework of HIFI. 
Sections~\ref{sec-methodology-filtering-paths} and~\ref{sec-methodology-inference} present the corresponding design principles, while subsequent sections~\ref{sec-unveil-fp} and~\ref{sec-locate-rov} instantiate them in measurement and inference, respectively.

\subsection{Unveiling Hidden Filtering Paths}\label{sec-methodology-filtering-paths}

To localize candidate ROV enforcement points, the first step is to identify \emph{filtering paths}—paths along which invalid route announcements are filtered. However, a fundamental challenge is that such paths are inherently unobservable in both the control and data planes, as invalid announcements are dropped before they can propagate along them.

There are two representative cases that may arise after ROV filtering occurs:

\emph{Case 1}. There exists an alternative path to the invalid prefix. In this case, the \emph{filtering path} clearly differs from that alternative path. Previous studies often assume that, in the absence of ROV, the paths to valid and invalid prefixes originating from the same AS should be identical. Consequently, if these two paths differ, they assume that the path taken by the valid prefix represents the \emph{filtering path} (which filtered the invalid announcement, forcing the selection of the alternative path). However, this assumption is challenged by Prefix-Specific Routing
(PSR), where the origin or intermediate ASes may apply different
routing policies to different prefixes.

\begin{figure}[t]
\centering
\includegraphics[width=\linewidth]{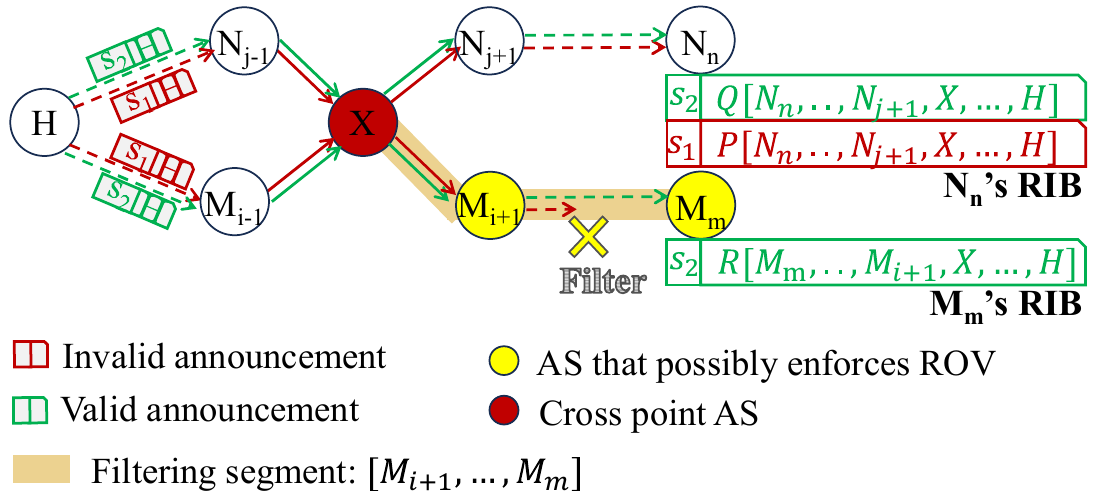}
\caption{Inference logic.}
\label{fig-scenario}
\end{figure}

\emph{Case 2}. There is no alternative path to the invalid prefix after ROV filtering occurs. As shown in Figure~\ref{fig-scenario}, a remote AS $M_m$ lacks a route to the invalid prefix $s_1$ announced by AS $H$. If another AS also announces $s_1$ (competing with $H$), $M_m$ may select one of the competing routes based on standard routing policies, where no ROV filtering can be inferred. Conversely, if no other AS announces $s_1$ (which we term a \emph{unique-origin invalid prefix}), we argue that a \emph{filtering path}  can be inferred if the following conditions hold:

\textbf{\emph{Condition-1}. AS $M_m$ lacks a route to the unique-origin invalid prefix $s_1$ originated by $H$.}

\textbf{\emph{Condition-2}. AS $M_m$ observes a path $R$ to a valid prefix $s_2$ that is also originated by $H$, and $s_2$ has the same prefix length as the invalid prefix $s_1$.}

\textbf{\emph{Condition-3}. A path $P$ to $s_1$ is observed from another remote AS $N_n$. Paths $P$ and $R$ intersect at AS $X$, and the AS relationships between $X$ and its respective neighbors—both upstream and downstream—are identical across both paths.}

The same-prefix-length requirement applies to the valid prefix $s_2$ used to construct the expected route to the invalid prefix $s_1$. It reduces cases where the valid and invalid prefixes may follow different propagation policies simply because they have different prefix lengths.
 
In \emph{Condition-3}, the intersection AS $X$ receives announcements for both the invalid prefix $s_1$ and the valid prefix $s_2$, and propagates the invalid announcement to its next hop $N_{j+1}$. Given that the AS-relationships between $X$ and its respective neighbors are identical in $P$ and $R$, the valley-free model~\cite{ref-globecom00}\footnote{Gao et al.~\cite{ref-globecom00} observed that ASes propagate routing updates according to their business relationships: updates received from customers are forwarded to all neighbors, whereas updates from peers or providers are forwarded only to customers.} suggests that $X$ should also propagate the invalid announcement to $M_{i+1}$. Consequently, all downstream ASes along $R$ should similarly propagate the invalid announcement, as they did for the valid prefix. Therefore, the remote AS $M_m$ \textbf{should have observed a path $T$} to the invalid prefix $s_1$, composed of the first segment of $R$ ($[M_m, \dots, M_{i+1}]$) and the second segment of $P$ ($[X, N_{j-1}, \dots, H]$). This theoretical expectation contradicts \emph{Condition-1}, which states that $M_m$ lacks a route to $s_1$.

We therefore treat the candidate path $T$ as evidence of filtering: under the topological conditions above, $M_m$ should have observed a route to $s_1$ unless the invalid announcement was filtered along $T$ or a residual PSR scenario invalidated the expected propagation. Accordingly, we designate $T$ as a \emph{candidate filtering path} and refer to the segment $[M_m,\dots,M_{i+1}]$ as the \emph{filtering segment}.

These conditions construct candidate filtering segments from the absence of a unique-origin invalid route, rather than merely from path divergence between valid and invalid prefixes. In addition, the same-prefix-length requirement suppresses route differences caused by prefix-length-dependent policies. Together, these constraints exclude broad classes of PSR-induced route differences. In particular, PSR that changes route selection or path shape while still leaving a route to the invalid prefix available at $M_m$ cannot satisfy \emph{Condition-1}. Likewise, origin-side prefix-specific propagation that causes the valid and invalid routes to diverge without producing a common witness at $X$ cannot generate a candidate filtering segment. 

To obtain an empirical view of how often HIFI's topological
constraints exclude path-divergence cases that may arise from PSR,
we examine valid routes collected on August 1, 2025 from RouteViews
and RIPE RIS, thereby avoiding differences caused by ROV. Among
same-origin prefix pairs with distinct observed AS paths, after
excluding path-prepending, loop, and AS-SET artifacts, 82\% do not
satisfy the common-witness topology required by
\emph{Condition-3}. These cases therefore cannot contribute candidate
filtering segments to HIFI. This result shows that the topological
constraints discard most observed same-origin path divergences before
tomographic inference, substantially reducing HIFI's exposure to PSR
relative to an unconstrained path-difference approach.

\subsection{Enabling IG-Level Inference}\label{sec-methodology-inference}

The filtering segments identified above indicate paths along which an invalid announcement should have propagated but did not. However, a filtering segment alone does not reveal which AS, or which IG within that AS, performed the filtering. HIFI therefore combines filtering segments with \emph{non-filtering paths}---observed paths that successfully propagate invalid announcements---to infer IG-level enforcement. These two types of observations provide complementary constraints: a filtering segment requires at least one traversed IG to enforce ROV, whereas a non-filtering path indicates that all traversed IGs permit the invalid announcement. Meanwhile, measurement artifacts (e.g., incomplete traceroutes and IP-to-AS mapping errors), temporal changes, and implementation inconsistencies may produce conflicting filtering and non-filtering observations.

\vspace{6pt}
\noindent \textbf{Path-Or tomography.}
A natural approach is to adapt the conventional Path-Or tomography used in prior work~\cite{ref-imc20,ref-ndss22} to IG-level observations. For an IG $i$, let $z_i\in[0,1]$ denote the probability of permitting an invalid route, with a smaller $z_i$ indicating a higher likelihood of ROV enforcement. The continuous variables are used to accommodate noisy or inconsistent observations. For an observation $j$ traversing a set of IGs $N_j$, let $y_j=1$ denote that the path propagates the invalid route and $y_j=0$ denote that it filters the invalid route. The likelihood of an individual observation is

\[
\left\{
\begin{array}{l}
p(y_j=1 \mid Z)=\displaystyle\prod_{i \in N_j} z_i, \\[4pt]
p(y_j=0 \mid Z)=1-\displaystyle\prod_{i \in N_j} z_i.
\end{array}
\right.
\]

For observations $S=(y_1,\ldots,y_M)$, the likelihood is

\[
\mathcal{L}(Z;S)=p(S\mid Z)=\prod_{j=1}^{M}p(y_j\mid Z).
\]

The Path-Or model preserves the causal semantics of a filtering segment by requiring at least one IG on the segment to explain the observed filtering. However, its OR structure creates a known attribution-masking limitation~\cite{ref-imc20}: when multiple enforcing IGs co-occur on the same filtering segments, one IG can provide a strong explanation for the observed filtering, leaving the remaining co-occurring candidates with little additional filtering support even if they also enforce ROV. As ROV deployment becomes more prevalent, such co-occurrence becomes increasingly likely, making Path-Or increasingly conservative for ROV attribution.

\vspace{6pt}
\noindent \textbf{Error-tolerant Boolean tomography.}
To address attribution ambiguity in the Path-Or tomography, we introduce an error-tolerant Boolean tomography model. We represent the ROV state of each IG using a binary variable $x_i$, where $x_i=1$ indicates that IG $i$ deploys ROV and $x_i=0$ otherwise. At the same time, to tolerate measurement errors and inconsistent observations, we introduce observation-level binary violation variables $u_j,v_j\in\{0,1\}$, allowing individual observations to remain inconsistent with the inferred binary IG states at a controlled cost.

Let $\mathcal{F}=\{j:y_j=0\}$ denote the filtering observations and $\mathcal{P}=\{j:y_j=1\}$ denote the non-filtering observations. If the observations are error-free, the Boolean ROV states should satisfy

\[
\left\{
\begin{array}{ll}
\sum_{i\in N_j}x_i \geq 1, &j\in\mathcal F, \\[4pt]
x_i = 0, &i\in N_j,\ j\in\mathcal P.
\end{array}
\right.
\]

The first constraint expresses the causal OR semantics of filtering: at least one IG in a filtering observation must deploy ROV. The second constraint states that a non-filtering observation should contain no ROV IG.

We relax these constraints using the violation variables $u_j$ and $v_j$:

\[
\left\{
\begin{array}{ll}
\sum_{i\in N_j}x_i+u_j \geq 1, &j\in\mathcal F, \\[4pt]
x_i \leq v_j, &i\in N_j,\ j\in\mathcal P.
\end{array}
\right.
\]

For a filtering observation, $u_j=0$ leaves the original constraint unchanged, whereas $u_j=1$ allows observation $j$ to remain unexplained and records one violation. For a non-filtering observation, $v_j=0$ retains the original requirement that every IG in the observation has $x_i=0$. If any IG in the observation is inferred as ROV, the corresponding constraint requires $v_j=1$, recording one violation for the entire observation regardless of how many ROV IGs it contains.

We therefore define the total violation count of an assignment $(\mathbf{x},\mathbf{u},\mathbf{v})$ as

\[
L(\mathbf{x},\mathbf{u},\mathbf{v})=
\sum_{j\in\mathcal F}u_j+
\sum_{j\in\mathcal P}v_j,
\]
and first determine the minimum number of observation violations:

\[
V^*=
\min_{\mathbf{x},\mathbf{u},\mathbf{v}}
L(\mathbf{x},\mathbf{u},\mathbf{v}).
\]

For each IG $i$, we then test whether either enforcement state is required to attain $V^*$. We force $x_i=0$ and $x_i=1$, respectively, and solve

\[
V_i^-=
\min_{\substack{\mathbf{x},\mathbf{u},\mathbf{v}\\x_i=0}}
L(\mathbf{x},\mathbf{u},\mathbf{v}),
\qquad
V_i^+=
\min_{\substack{\mathbf{x},\mathbf{u},\mathbf{v}\\x_i=1}}
L(\mathbf{x},\mathbf{u},\mathbf{v}),
\]
with the corresponding violation margins
\[
\Delta_i^{V,-}=V_i^--V^*,
\qquad
\Delta_i^{V,+}=V_i^+-V^*.
\]

If $\Delta_i^{V,-}\geq1$, forcing IG $i$ to be non-ROV necessarily worsens the minimum observation fit, meaning that every minimum-violation explanation requires $x_i=1$; we therefore infer IG $i$ as ROV. Symmetrically, if $\Delta_i^{V,+}\geq1$, forcing IG $i$ to be ROV necessarily worsens the minimum observation fit, and we infer it as non-ROV. If both margins are zero, both states occur in equally well-fitting explanations and the IG remains uncertain. Because $x_i$ is binary, the two positive-margin conditions cannot hold simultaneously.

The final classification is
\begin{equation}
    \operatorname{state}(i)=
    \begin{cases}
        \mathrm{ROV},
        &\Delta_i^{V,-}\geq1,\\
        \mathrm{nonROV},
        &\Delta_i^{V,+}\geq1,\\
        \mathrm{uncertain},
        &\text{otherwise}.
    \end{cases}
    \label{eq:final-ig-classification}
\end{equation}

The Boolean model assigns a resolved ROV or non-ROV state only when that state is required across all minimum-violation explanations. This preserves the causal OR semantics of filtering observations while leaving interchangeable candidates uncertain, rather than turning attribution ambiguity into evidence for or against enforcement. In this way, the model mitigates the attribution masking that arises when Path-Or concentrates filtering evidence on some co-occurring candidates while leaving others weakly supported.

\section{Unveiling Filtering Segments in the Wild}\label{sec-unveil-fp}

Guided by the rationale of HIFI, we identify \emph{filtering segments} in the wild using both control-plane and data-plane measurements.

\vspace{0.5\baselineskip}
\noindent \textbf{Conservative identification of invalid announcements.} Because a BGP snapshot and an ROA snapshot are not perfectly synchronized, we do not determine route validity from a single ROA snapshot.  For a BGP snapshot taken at time $t$, we collect all available ROA snapshots~\cite{ref-roasource} within $[t-2\,\mathrm{h},t+2\,\mathrm{h}]$.  We retain a prefix--origin pair as \emph{strictly invalid} only if it is classified as Invalid by every ROA snapshot in this window. Therefore, we use a date only when the ROA snapshots cover the entire four-hour window. 

For each available date, we collect IPv4 RIB dumps from RouteViews and RIPE RIS, discarding routes with prefixes longer than /24, containing AS sets or non-numeric ASNs, or with AS-level
loops. We further exclude Multi-Origin-AS (MOAS) prefixes when constructing the unique-origin invalid-prefix set.

For each target prefix, we examine paths satisfying the \emph{three conditions} outlined in \S\ref{sec-methodology-filtering-paths}. We detail the exploration process for each measurement plane below.

\subsection{Control-Plane Measurement} \label{subsec-cp}

\textbf{Identifying VPs satisfying \emph{Condition-1.}} 
\emph{Condition-1} requires the absence of a route to a unique-origin invalid prefix at an observation point. In the control plane, we use Full VPs as these observation points. To mitigate route aggregation, which may obscure prefix visibility for reasons unrelated to ROV, we exclude invalid prefixes that have covering parent prefixes or sub-prefixes announced by the same origin. For each snapshot, we then identify the strictly invalid prefixes for which each Full VP has no RIB entry.

\vspace{6pt}
\textbf{Collecting valid routes satisfying \emph{Condition-2}.} For each Full VP $M_1$ missing such an invalid prefix $s_1$ originated by $H$, we collect its routes to valid prefixes of the same prefix length originated by $H$.

\vspace{6pt}
\textbf{Identifying filtering segments via \emph{Condition-3}.} We then gather routes to the invalid prefix $s_1$ observed at other VPs. A \emph{filtering segment} is identified if such an invalid route $P$ intersects a valid route $R$ at AS $X$, provided the AS relationships between $X$ and its neighbors are identical on both paths. The segment is from $M_m$ to $M_{i+1}$ (the hop preceding $X$ in $R$).

We computed the control-plane filtering observations from one RIB snapshot at 00:00 UTC on each day from August 11 through August 28, 2025 (18 daily snapshots). Depending on the day, 68--69 RIB files and 675--691 Full-VP sessions were available. Each filtering observation is represented by its AS-level filtering segment together with the intersection AS $X$. This process yielded 113,738 distinct filtering observations covering 882 ASes.

\begin{figure}[t]
  \centering
  \includegraphics[width=.75\linewidth]{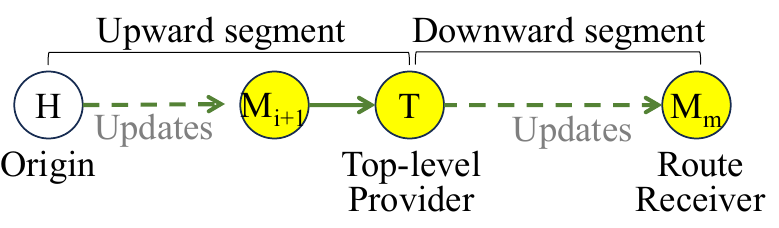}
  \caption{Typical structure of control-plane filtering segments.}
  \label{fig-routingmodel}
\end{figure}

\vspace{6pt}

\noindent \textbf{Structural analysis of filtering observations.}
The 113,738 filtering observations cover only 882 unique ASes, indicating substantial topological concentration. As illustrated in Fig.~\ref{fig-routingmodel}, under the valley-free routing model~\cite{ref-globecom00}, their filtering segments typically extend from a Full VP along the upward path toward the Internet core. Indeed, 82\% of the observations have filtering segments that terminate immediately before the top-level provider on the corresponding path. Moreover, 88\% of the paths from these Full VPs reach the top-level provider within two hops. Consequently, control-plane measurements primarily expose filtering behavior in upper-tier networks, motivating our data-plane measurements to extend visibility into lower-tier ASes.

\subsection{Data-Plane Measurement} \label{subsec-dp}

We utilize the RIPE Atlas platform~\cite{ref-atlas} to conduct active traceroute measurements. Identifying \emph{filtering segments} in the data plane, however, presents a fundamental challenge: determining \emph{Condition-1} (i.e., verifying that a probe source lacks a specific route).

\subsubsection{Inferring Route Absence via Longest Prefix Match} \label{sec-dp-c1}

\begin{figure}[t]
  \centering
  \includegraphics[width=\linewidth]{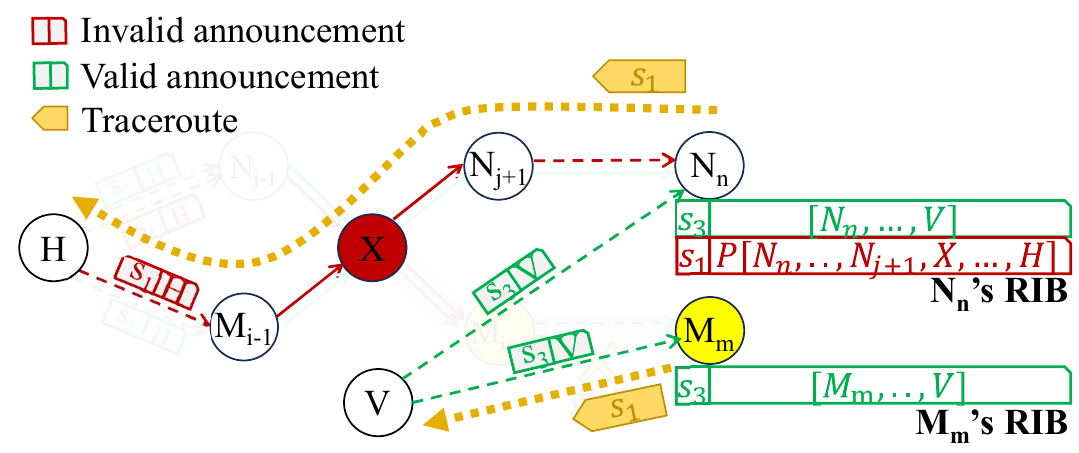}
  \caption{Inferring route absence via destination shift.}
  \label{fig-subpref_tracert}
\end{figure}

Unlike control-plane RIBs, active measurements cannot directly determine whether a probe lacks a route: failed reachability may result from firewall filtering, transient failures, or other data-plane artifacts. To overcome this ambiguity, we introduce an inference heuristic grounded in the BGP mechanism of Longest Prefix Match (LPM). We exploit the forwarding behavior of traffic: when a router lacks a route to a specific prefix, it does not necessarily drop the packet; instead, it forwards the packet according to the \emph{next most specific covering prefix} (i.e., the parent prefix).

This mechanism transforms a ``negative signal'' (route absence) into a measurable ``positive signal'' (destination shift). As illustrated in Fig.~\ref{fig-subpref_tracert}, consider a unique-origin invalid prefix $s_1$ (the subprefix) covered by a valid parent prefix $s_3$. If a probe $M_m$ lacks a route to $s_1$, the LPM mechanism will automatically redirect traffic to the valid parent $s_3$, terminating at $s_3$'s origin AS $V$. Therefore, if a traceroute targeting an IP within $s_1$ terminates at AS $V$ (where $V \neq H$), we infer that the probe source $M_m$ lacks a route to the invalid prefix $s_1$.

To ensure the reliability of this inference, we strictly select prefix pairs ($s_1$, $s_3$) to rule out ambiguities caused by multi-origin announcements or RPKI status conflicts. We require that: (1) the parent $s_3$ must be a \emph{valid}, unique-origin announcement originating from $V$; (2) $s_3$ must be the \emph{most specific} covering prefix of $s_1$, ensuring immediate fallback.

Across the August 11 and August 18 measurement rounds, these criteria yield 11,387 invalid subprefixes with a qualified valid parent, out of 23,440 strictly invalid unique-origin prefixes.\footnote{However, since ROV logic is intent-agnostic, routers treat such misconfigured subprefixes in the same way as hijacked announcements, making them feasible candidates for our measurement.}

\vspace{6pt}
\noindent \textbf{Optimized Target Selection Strategy.}
To balance measurement coverage against RIPE Atlas credit constraints~\cite{ref-atlas}, we use a four-stage filtering pipeline to select target pairs $(s_1,s_3)$ with reduced ambiguity.

(1) Eliminating topological ambiguity. To ensure that traceroute termination at either the subprefix origin $H$ or the parent-prefix origin $V$ uniquely identifies the route taken, we exclude pairs for which $H$ appears on observed BGP paths to $V$, or vice versa.

(2) Ensuring path intersection. To increase the likelihood of satisfying \emph{Condition-3}, we retain candidates whose routes share a ``must-pass hop'' after the origin with a same-origin valid prefix, excluding cases whose paths diverge too early to construct a useful filtering segment.

(3) Redundancy clustering. We group the remaining candidates into $(\mathrm{origin}, \mathrm{must\mbox{-}pass\ hop})$ clusters, since prefixes sharing the same origin AS and must-pass hop are expected to exhibit similar reachability behavior from a given probe.

(4) Reachability verification. Finally, we use Nmap~\cite{ref-nmap} to identify responsive IP addresses within each cluster, as our pilot measurements show that responsive targets are substantially more likely to yield complete traceroute paths.

This process yields 41 target groups. Their origins span multiple network tiers, including 7 large ISPs, 30 regional ISPs, and 2 stub ASes, and are distributed across 33 countries on four continents, providing substantial topological and geographic diversity.

\begin{figure}[t]
\centering
\includegraphics[width=.8\linewidth]{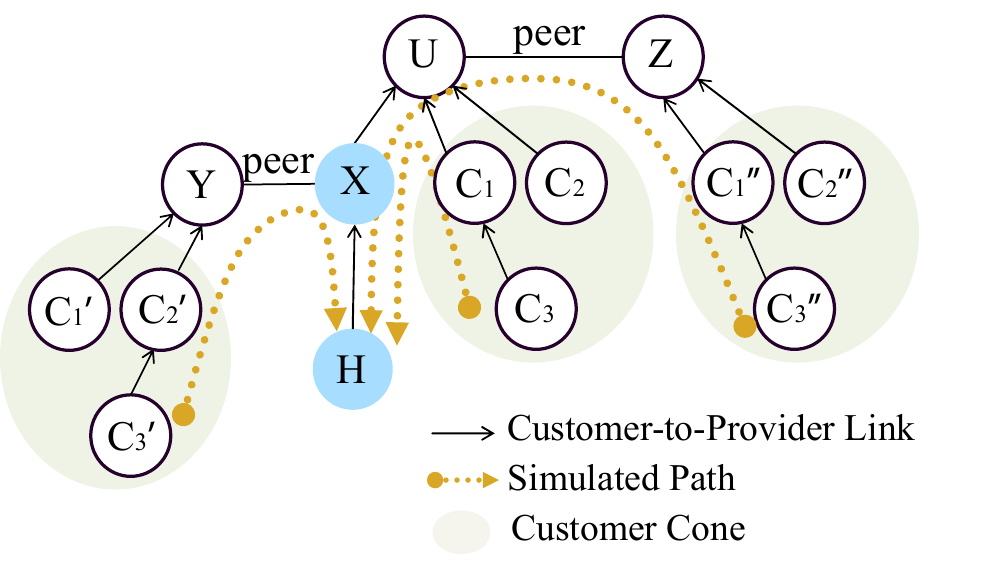}
\caption{Probe selection for \emph{Condition-1}.}
\label{fig-selectprobes}
\end{figure}

\vspace{6pt}
\noindent \textbf{Topology-aware Probe Prioritization.}
To complement the core-biased coverage of the control plane (\S\ref{subsec-cp}), we designed a selection strategy that prioritizes probes likely to uncover filtering segments in lower-tier networks.

Instead of exhaustive probing, we simulated valley-free paths from candidate probes to each target group. We specifically targeted probes located in the \emph{customer cones} of the group's immediate upstream neighbors (providers or peers of the must-pass hop $X$; see Fig.~\ref{fig-selectprobes}). To increase topological diversity, we excluded probes whose simulated paths traverse frequently occurring top-tier ASes (i.e., Tier-1s appearing in more than 1,000 control-plane filtering observations). This strategy reduces redundant backbone paths and focuses visibility on lower-tier networks, yielding an average of 1,310 selected probes per group spanning 820 stub and 1,152 edge/mixed ASes (with customer cones fewer than 500 ASes and direct customers
fewer than 50).

\vspace{10pt}

We use BdrmapIT~\cite{ref-bdrmapit} to map traceroute IP addresses to ASes. To determine the destination AS for verifying Condition-1, we employ an additional cross-prefix consistency check rather than relying on a single responsive hop. Specifically, we require the last responsive hop and the nearest preceding responsive hop belonging to a different BGP prefix to be mapped to the same AS. For traceroutes that do not reach the target address, we accept the last responsive hop as the terminal hop only if it belongs to the same BGP prefix as the target address; otherwise, we classify the path as incomplete. Unmappable hops are treated as non-responsive.

If the path terminates at the \emph{parent origin} ($V$) rather than the \emph{subprefix origin} ($H$), it provides evidence of the destination shift described in \S\ref{sec-dp-c1}, suggesting the probe lacks the invalid route.

Of the 39,000 traceroutes, 12,600 exhibited this distinct shift to the parent origin, successfully satisfying \emph{Condition-1} (in comparison, 8,400 paths reached the subprefix origin, and 18,000 terminated prematurely without reaching either).

\subsubsection{Collecting Valid Traceroute Paths Satisfying Condition-2}

Among the 39 target origin ASes, 23 yielded probes satisfying \emph{Condition-1}. For these 23 origin ASes, we used the qualified probes---an average of 545 per origin AS---to collect paths toward their 2,820 valid prefixes having the same prefix length as the corresponding invalid prefixes.

To capture diverse valid paths without the overhead of exhaustive probing (an average of 122 prefixes per origin), we implemented a stepwise strategy. We began with a scan for live IPs within valid prefixes. This yielded an 83\% success rate, compared with 10\% observed for invalid subprefixes~\cite{ref-liveips}. Leveraging these live IPs, we launched traceroutes from each qualified probe to a random subset of three valid prefixes. The strategy is adaptive: we expand measurements to the remaining prefixes only if distinct AS-level paths are observed among the initial set. This approach effectively balanced efficiency and coverage: we detected path splitting (evidence of PSR) in 41\% of the 12,600 probed pairs (averaging 2.5 paths per pair), ultimately yielding \textbf{20,600 valid paths} that satisfy \emph{Condition-2}.

\subsubsection{Identifying Filtering Segments via Condition-3}\label{sec-dp-c3}

To avoid the significant overhead of launching exhaustive traceroutes for invalid paths, we correlated the 20,600 valid traceroute paths with invalid BGP routes observed in the corresponding measurement rounds. We found that 18,680 valid traceroute paths could be paired with an
invalid BGP route satisfying Condition-3, i.e., the two paths intersect
at an AS whose corresponding upstream and downstream relationships are
identical across the two paths. This high pairing rate indicates that our probe selection strategy effectively targeted paths suitable for \emph{Condition-3}.

From these pairs, we extracted the segment from the probe to the hop preceding the intersection and represented each filtering observation by this segment together with the intersection AS $X$. This yielded 10,263 distinct filtering observations covering 3,216 ASes. In contrast, the control-plane measurement produced 113,738 filtering observations covering only 882 ASes, demonstrating the substantially broader AS coverage of the data-plane observations and extending inference visibility to lower-tier networks.

\subsection{Non-Filtering Paths and Final Observation Set}

We complement the filtering observations with non-filtering paths that successfully propagate invalid announcements, providing evidence against ROV filtering along the traversed IGs. Each distinct path constitutes a non-filtering observation. For the August 11 and August 18 data-plane rounds, this set includes invalid BGP routes and successful RIPE Atlas traceroutes. We further collect one 00:00 UTC RouteViews--RIS RIB snapshot per day from August 1 through August 31, 2025. Applying the complete four-hour ROA-window requirement retains 17 of the 31 dates; on each retained date, a BGP route is included only if its prefix--origin pair remains strictly invalid throughout the $\pm2$-hour ROA window. 
 
Combining the deduplicated control- and data-plane observations yields 123,182 distinct filtering observations and 96,281 distinct non-filtering observations, collectively covering 4,499 ASes. 
 
\section{Locating ROV Enforcement Points} \label{sec-locate-rov}

\subsection{Decomposing AS-Level Observations into IGs}
\label{sec-ig-variables}

Using AS-level paths obtained from BGP observations and BdrmapIT-mapped traceroutes, we map each filtering segment and each non-filtering path to a sequence of IGs. This transformation allows HIFI to distinguish whether an AS filters routes received from neighbors of different relationships, e.g., provider, customer, or peer, rather than treating the AS as a single uniform enforcement unit.

Crucially, the direction of our observed paths, from a VP toward the
origin AS, is \emph{opposite} to the propagation direction of BGP
announcements. We therefore determine the IG according to
how an AS receives a route from its next hop toward the origin.

Consider two adjacent ASes $M_k$ and $M_{k-1}$ on an observed AS-level
path. Let $\tau(M_k, M_{k-1})$ denote the AS relationship of $M_{k-1}$
viewed from $M_k$. For example,
$\tau(M_k, M_{k-1})=\text{Provider}$ if $M_{k-1}$ is a provider of
$M_k$. We use $I(M_k, M_{k-1})$ to denote the IG associated
with this observed AS hop. For a provider, customer, or direct-peer
link, the route is received directly by $M_k$ from $M_{k-1}$, and the
corresponding group is the AS-specific IG:
 
\[
I(M_k,M_{k-1}) =
(M_k,\tau(M_k,M_{k-1})).
\]

We derive AS relationships primarily from the CAIDA AS-relationship
dataset~\cite{ref-as-rel}, augmented with HELA data~\cite{ref-ton25}
to maximize topological coverage.

Besides ordinary direct peering, an AS may participate in route-server peering at an IXP. To isolate observations that may involve an IXP route server, we match traceroute-hop addresses against the \texttt{ipaddr4} field of PeeringDB's \texttt{netixlan} records. If the matched record has \texttt{is\_rs\_peer} set to \emph{true}, we map the observed hop to an AS- and IXP-specific IG:

\[
I(M_k,M_{k-1})=
\left(M_k,\operatorname{IXP}(M_k,M_{k-1})\right),
\]

\noindent where $\operatorname{IXP}(M_k,M_{k-1})$ identifies the IXP traversed by the observed hop. Otherwise, the hop remains in the ordinary peer IG $(M_k,\mathrm{Peer})$. This separation prevents filtering potentially associated with an IXP route server from being attributed to $M_k$'s general peer IG. Because an IXP interface registered for route-server peering may also support bilateral sessions, this mapping does not by itself assume that a particular route was learned through the route server.

For a non-filtering path represented as

\[
P = [M_m, M_{m-1}, \ldots, M_1, H],
\]

\noindent where $H$ is the origin AS of the invalid announcement, the
path is mapped to the following sequence of IGs:

\[
[I(M_m,M_{m-1}), I(M_{m-1},M_{m-2}), \ldots, I(M_1,H)].
\]

The origin AS $H$ itself is not mapped to an IG because it
originates, rather than receives, the announcement.

For a filtering segment

\[
P = [M_m, M_{m-1}, \ldots, M_{i+1}],
\]

\noindent where $M_{i+1}$ is immediately downstream of the intersection AS $X$ (see Fig.~\ref{fig-scenario}), the filtering segment is mapped
to

\[
[I(M_m,M_{m-1}), I(M_{m-1},M_{m-2}), \ldots,
I(M_{i+1},X)].
\]

Ultimately, this process decomposes the 4,499 ASes observed across 219,463 path-derived observations into 6,915 ordinary relationship-based IGs and 2,046 AS--IXP IGs, for a total of 8,961 inference units. We use the 6,915 ordinary IGs in the AS-level deployment analysis and analyze the AS--IXP IGs separately in Section~\ref{subsec-ixp-inference}.

\subsection{Inference Configuration}\label{subsec-twomodels}

Before inference, within each measurement source, we separately deduplicate filtering and
non-filtering observations by their IG incidence sets, so that repeated
paths inducing the same Boolean constraint are counted only once.

We instantiate the Path-Or and error-tolerant Boolean formulations introduced in \S\ref{sec-methodology-inference} over the IG-level observations constructed above.

\vspace{6pt}
\noindent \textbf{Path-Or tomography.}
Based on the likelihood model in \S\ref{sec-methodology-inference}, we estimate the posterior distribution of the IG-level variables $Z$, $p(Z\mid S)\propto p(Z)\mathcal{L}(Z;S)$, using Markov Chain Monte Carlo (MCMC) sampling~\cite{ref-imc20}. We run MCMC for 2,000,000 iterations, discard the first 500,000 iterations as burn-in, and retain every 200th sample, yielding 7,500 joint posterior samples. We use a $\operatorname{Beta}(0.5,0.5)$ prior for each $z_i$. For IG $i$, we define its estimated ROV score as
\[
s_i=1-\operatorname{mean}(z_i).
\]
Following prior ROV inference work~\cite{ref-ndss22}, we use $s_i>0.7$ for ROV, $s_i<0.3$ for non-ROV, and $0.3\leq s_i\leq0.7$ for mixed or ambiguous behavior. We additionally quantify posterior concentration as
\[
c_i=1-\left(q_{0.975}(z_i)-q_{0.025}(z_i)\right),
\]
where $q_p(z_i)$ is the $p$-quantile of the retained posterior samples. An IG receives an ROV or non-ROV label only when $c_i\geq0.5$; otherwise, it is classified as uncertain. Mixed IGs are also treated as non-resolved and are included in the uncertain category in our coverage and consistency comparisons.

\vspace{6pt}
\noindent \textbf{Error-tolerant Boolean tomography.}
We solve the minimum-violation optimization and forced-state tests defined in \S\ref{sec-methodology-inference} using the \texttt{milp} interface in SciPy~\cite{virtanen2020scipy}. 

Before inference, we separately deduplicate filtering and non-filtering
observations by their IG incidence sets, so that repeated paths inducing
the same Boolean constraint are counted only once. Each retained
observation therefore contributes one unit to the violation objective,
preventing frequently repeated routing patterns from dominating the
optimization.

The Boolean model requires no additional score threshold: resolved ROV and non-ROV states are determined directly by the forced-state violation margins in Eq.~\ref{eq:final-ig-classification}. Here, $\Delta_i^{V,-}$ and $\Delta_i^{V,+}$ measure the increase in the minimum violation count when IG $i$ is forced to be non-ROV and ROV, respectively. We additionally use these margins to quantify robustness:
$\Delta_i^{V,-}\ge2$ or $\Delta_i^{V,+}\ge2$ guarantees that the
corresponding inference remains required after deleting any single
deduplicated observation, since forcing the opposite state would still
incur at least one additional violation.

\section{Model Evaluation and Selection}
\label{sec:model-evaluation}

\subsection{Coverage of Resolved Inferences}
\label{subsec-res-coverage}

Among the 6,915 ordinary IGs included in the main AS-level analysis,
Path-Or produces sufficiently concentrated posteriors for 2,549 IGs:
312 are classified as ROV, 2,203 as non-ROV, and 34 have intermediate
scores and are classified as mixed. The remaining 4,366 IGs do not
satisfy the posterior-concentration requirement and therefore remain
uncertain. Because mixed outcomes do not provide a resolved ROV or
non-ROV state, we also include the 34 mixed IGs in the uncertain
category for subsequent coverage and consistency analyses, yielding
4,400 uncertain IGs in total.

Among the 2,549 IGs with sufficiently concentrated posteriors, only
34 (1.3\%) have intermediate scores. This rarity suggests that
relationship-based IGs provide a useful inference granularity for the
available observations: when the posterior is sufficiently
concentrated, it almost always supports a clear ROV or non-ROV
classification rather than an intermediate estimate.

We further aggregate resolved ROV and non-ROV IG inferences to the AS level. IXP-associated, mixed, and uncertain IGs are excluded from this aggregation. An AS is classified as \emph{only-ROV} if it has at least one ROV IG and no non-ROV IG, \emph{only-non-ROV} if it has at least one non-ROV IG and no ROV IG, and \emph{partial} if it has both. ASes without any resolved IG-level inference remain uncovered by HIFI. Path-Or produces 212 only-ROV, 1,642 only-non-ROV, and 28 partial ASes, covering 1,882 ASes in total.

Among these 6,915 ordinary IGs, the Boolean model produces 907 ROV IGs and 2,808 non-ROV IGs, leaving 3,200 uncertain. The ROV and non-ROV inferences cover 676 and 2,096 ASes, respectively. At the AS level, these inferences produce 572 only-ROV, 1,992 only-non-ROV, and 104 partial ASes, covering 2,668 ASes in total.

As a stricter robustness check, we further require a violation margin of at least two, such that the inferred state remains necessary after deleting any single deduplicated observation. Even under this criterion, Boolean identifies 392 ROV IGs and 2,162 non-ROV IGs, yielding 55 ASes with partial ROV deployment.

Table~\ref{tab:inference-coverage} summarizes the comparison. Boolean increases IG and AS coverage compared with Path-Or. The difference is largest on the ROV side: Boolean certifies 907 ROV IGs, 2.9$\times$ the 312 inferred by Path-Or. It also identifies 104 partial ASes, 3.7$\times$ the 28 found by Path-Or.

\begin{table}[t]
    \centering
    \caption{Numbers of IG- and AS-level inference states produced by
the Path-Or and Boolean models.}
    \label{tab:inference-coverage}
    \begin{tabular}{lrrrrrr}
        \toprule
        & \multicolumn{3}{c}{IG-level}
        & \multicolumn{3}{c}{AS-level} \\
        \cmidrule(lr){2-4}\cmidrule(lr){5-7}
        Model & ROV & non-ROV & Uncertain
        & \makecell{Only-\\ROV}
        & \makecell{Only-\\non-ROV}
        & Partial \\
        \midrule
        Path-Or
        & 312 & 2,203 & 4,400
        & 212 & 1,642 & 28 \\
        Boolean
        & 907 & 2,808 & 3,200
        & 572 & 1,992 & 104 \\
        \bottomrule
    \end{tabular}
\end{table}

This difference is consistent with the attribution-masking behavior described in Section III-B. Once an IG gives Path-Or a high-probability explanation for a filtering segment, co-occurring IGs receive little additional filtering evidence. Boolean instead tests whether each IG state is required across all minimum-violation explanations, thereby distinguishing observation-required IGs from interchangeable alternatives without relying on a single dominant explanation.

\subsection{External Reference Datasets and Cross-Source Consistency}\label{sec:external-datasets}

To examine how the inferences produced by our two models agree with existing measurements, we use four AS-level reference datasets.

\textbf{Cloudflare ROV records}~\cite{ref-cloudflare}. Cloudflare publishes operator-reported records of ROV deployment. Because a non-ROV record may become stale after the corresponding AS deploys ROV, we use only its 168 ROV-positive AS records, excluding peer-only ROV labels.

\textbf{DP ROV inferences}~\cite{ref-usenix23data}. DP~\cite{ref-usenix23} uses controlled measurements to infer ROV and non-ROV ASes, reducing PSR-induced ambiguity. Its measurements were conducted in 2022~\cite{ref-usenix23data}. As with Cloudflare, we exclude its historical non-ROV results and use only the 357 ASes assigned its strictest ROV label.

\textbf{APNIC and ROVista scores}~\cite{ref-apnic,ref-imc23}. APNIC and ROVista conduct longitudinal reachability measurements involving valid and invalid announcements and assign ROV-related scores to target ASes. A high score indicates that ROV is enforced somewhere along the path to the target AS, but does not necessarily indicate that the target AS itself enforces ROV. Conversely, a low score indicates that invalid announcements remain reachable along the observed paths, providing non-ROV evidence for the target AS. For each analysis period, we average the available scores of each AS and define APNIC-low as an average APNIC score below 10 on its 0--100 scale and ROVista-low as an average ROVista score below 0.1 on its 0--1 scale. We use these ASes as low-score reference sets.

We construct three combined low-score datasets from the APNIC and ROVista results. \emph{Both-low} is the intersection of APNIC-low and ROVista-low, whereas \emph{either-low} is their union. \emph{Unopposed-low} includes ASes that are low in both datasets or low in one dataset and absent from the other; it excludes ASes for which the other dataset reports an intermediate or high score.

Cloudflare and DP share 35 ROV-positive ASes, giving a deduplicated union of 490 ASes, which we call \emph{external ROV}. Before comparing HIFI with these datasets, we examine their cross-source consistency. Because most timestamped Cloudflare records predate 2022 and the DP measurements were conducted in 2022 without monthly information, we average the APNIC and ROVista scores over December 2022 for this consistency check. This period follows most timestamped Cloudflare records and falls near the end of the DP measurement year. The choice relies on the expectation that an AS that has deployed ROV is more likely to retain it than to withdraw it, while keeping the score-based measurements temporally close to the ROV-positive records. During this period, APNIC-low, ROVista-low, both-low, either-low, and unopposed-low contain 37,312, 23,687, 16,662, 44,337, and 38,580 ASes, respectively.

\begin{table}[t]
    \centering
    \caption{Cross-source disagreement between ROV-positive and low-score reference sets in December 2022.}
    \label{tab:external-source-disagreement}
    \begin{tabular}{lrrr}
        \toprule
        External comparison & \makecell{Comparable\\ASes} & Conflicts & \makecell{Conflict\\ratio} \\
        \midrule
        Cloudflare ROV vs. APNIC-low & 145 & 44 & 30.34\% \\
        Cloudflare ROV vs. ROVista-low & 113 & 26 & 23.01\% \\
        DP strict ROV vs. APNIC-low & 328 & 189 & 57.62\% \\
        DP strict ROV vs. ROVista-low & 250 & 152 & 60.80\% \\
        \addlinespace
        External ROV vs. either-low & 440 & 256 & 58.18\% \\
        External ROV vs. both-low & 330 & 143 & 43.33\% \\
        External ROV vs. unopposed-low & 440 & 205 & 46.59\% \\
        \bottomrule
    \end{tabular}
\end{table}

For each comparison, we define \emph{comparable ASes} as ROV-positive ASes covered by the relevant score-based source or sources, including ASes with low, intermediate, and high scores. \emph{Conflicts} are comparable ASes with low scores, and the \emph{conflict ratio} is the number of conflicts divided by the number of comparable ASes. Table~\ref{tab:external-source-disagreement} reveals substantial disagreement across external datasets even after temporal alignment. In particular, 43.33\% of external-ROV ASes covered by both score-based
datasets are classified as low by both, while 46.59\% of external-ROV
ASes covered by at least one score-based dataset fall into the
unopposed-low set. These disagreements may arise from methodological differences, but may also reflect heterogeneous ROV deployment: different measurements can traverse different IGs of the same AS and observe different enforcement behavior.

\begin{table*}[t]
    \centering
    \caption{AS-level consistency with external reference datasets.}
    \label{tab:external-consistency}

    \begin{minipage}[t]{0.42\textwidth}
        \centering
        \textbf{(a) ROV-positive datasets}

        \vspace{2pt}
        \setlength{\tabcolsep}{3pt}
        \begin{tabular}{ccrrrr}
            \toprule
            \makecell{ROV-positive\\Dataset} &
            Method &
            Covered &
            \makecell{Only-\\ROV} &
            Partial &
            \makecell{Only-\\non-ROV} \\
            \midrule

            \multirow{3}{*}{\makecell{Cloudflare\\(168 ASes)}}
            & Path-Or & 64 & 54 & 1 & 9 \\
            & Boolean & 82 & 72 & 1 & 9 \\
            & ROV-MI  & 51 & 39 & -- & 12 \\

            \addlinespace

            \multirow{3}{*}{\makecell{DP strict\\(357 ASes)}}
            & Path-Or & 95  & 41 & 2 & 52 \\
            & Boolean & 130 & 79 & 7 & 44 \\
            & ROV-MI  & 112 & 88 & -- & 24 \\

            \bottomrule
        \end{tabular}
    \end{minipage}
    \hfill
    \begin{minipage}[t]{0.56\textwidth}
        \centering
        \textbf{(b) Low-score datasets (August 2025)}

        \vspace{2pt}
        \setlength{\tabcolsep}{3pt}
        \begin{tabular}{ccrrrrr}
            \toprule
            \makecell{Low-score\\Dataset} &
            Method &
            Covered &
            \makecell{Only-\\non-ROV} &
            Partial &
            \makecell{Only-\\ROV} &
            \makecell{Unresolved\\conflict (ratio)} \\
            \midrule

            \multirow{3}{*}{\makecell{Both-low\\(11,540 ASes)}}
            & Path-Or & 769 & 750 & 6 & 13 & 12 (1.56\%) \\
            & Boolean & 766 & 735 & 12 & 19 & 18 (2.35\%) \\
            & ROV-MI  & 491 & 312 & -- & 179 & 177 (36.05\%) \\

            \addlinespace

            \multirow{3}{*}{\makecell{Unopposed-low\\(37,594 ASes)}}
            & Path-Or & 1,082 & 1,053 & 7 & 22 & 21 (1.94\%) \\
            & Boolean & 1,085 & 1,019 & 22 & 44 & 40 (3.69\%) \\
            & ROV-MI  & 1,771 & 1,165 & -- & 606 & 604 (34.11\%) \\

            \bottomrule
        \end{tabular}
    \end{minipage}
\end{table*}

\subsection{Cross-Granularity Consistency Evaluation}
\label{sec:eval-consistency}

The above cross-source disagreements motivate an IG-centered consistency analysis. Because the external reference datasets provide AS-level labels, we first use HIFI's summarized only-ROV, only-non-ROV, and partial AS categories for direct comparison. Note that these categories describe only the IGs for which HIFI produces resolved inferences and do not assume uniform deployment across the remaining IGs. We then examine the individual IG inferences underlying apparent conflicts to determine whether the disagreements can be explained by heterogeneous ROV deployment or supported by other evidence.

We additionally reimplement ROV-MI~\cite{ref-ndss22}, a representative ROV inference method based on path comparison, and apply it to measurements collected during the same August 2025 period as HIFI. Because ROV-MI produces AS-level labels, we compare it directly with the external labels at the AS level.

\vspace{0.5\baselineskip}
\noindent \textbf{ROV-positive datasets.}
Table~\ref{tab:external-consistency}(a) provides an AS-level summary for comparison with ROV-MI. Compared with Path-Or, Boolean expands coverage from 64 to 82 Cloudflare ASes and from 95 to 130 DP ASes. This gain comes primarily from additional only-ROV and partial ASes, while the number of only-non-ROV ASes remains unchanged for Cloudflare and decreases from 52 to 44 for DP.

The IG-level results further demonstrate this improvement. For Cloudflare, Boolean identifies 30 more ROV IGs than Path-Or; for DP, it identifies 62 more ROV IGs. Thus, Boolean recovers substantially more ROV deployment without increasing the number of only-non-ROV ASes in either dataset, consistent with its ability to avoid Path-Or's attribution masking.

The conflicts with Cloudflare and DP have identifiable contexts. Among the Boolean-covered ASes containing inferred non-ROV IGs, one Cloudflare AS and seven DP ASes are partial: HIFI also identifies ROV IGs within these ASes, while suggesting heterogeneous deployment. The remaining 9 Cloudflare and 44 DP ASes are only-non-ROV. Although the Cloudflare and DP records predate HIFI's measurements, explaining these conflicts solely by the time gap would require the ROV-positive ASes to have subsequently withdrawn ROV enforcement. Contemporaneous low scores from APNIC or ROVista provide additional evidence for interpreting such disagreements, as further examined below. These conflicts may therefore reflect heterogeneous deployment across IGs, temporal changes, or incorrect ROV-positive labels.

ROV-MI covers fewer ASes than Boolean in both datasets. Compared with Boolean, ROV-MI has more conflicts with Cloudflare but is more consistent with the raw DP labels. After restricting the DP dataset to ASes not labeled low by either APNIC or ROVista, Boolean is consistent with all 71 covered ASes, whereas ROV-MI still conflicts with 10 of 48. This comparison indicates that Boolean's apparent conflicts with DP are concentrated among ASes for which the external measurements themselves provide conflicting evidence.

\vspace{0.5\baselineskip}
\noindent\textbf{Low-score datasets.}
Given the cross-source disagreements identified in \S\ref{sec:external-datasets}, we evaluate HIFI and ROV-MI against two low-score datasets selected to reduce cross-source ambiguity: both-low, which provides stronger cross-source agreement on low scores, and unopposed-low, which offers broader coverage without explicit disagreement between the two score-based sources. For this evaluation, both datasets are constructed using APNIC and ROVista scores averaged over August 2025, matching the measurement period of HIFI and ROV-MI.

As shown in Table~\ref{tab:external-consistency}(b), Path-Or covers slightly more ASes in both-low (769 versus 766), whereas Boolean covers slightly more in unopposed-low (1,085 versus 1,082). Path-Or produces fewer only-ROV ASes that disagree with the low-score labels than Boolean: 13 versus 19 for both-low and 22 versus 44 for unopposed-low. Boolean identifies more partial ASes in both datasets, with 12 versus 6 for both-low and 22 versus 7 for unopposed-low.

At the IG level, 14 of Boolean's 33 ROV IGs in both-low ASes and 23 of its 71 ROV IGs in unopposed-low ASes belong to partial ASes where Boolean also infers non-ROV IGs. This presents a possible explanation based on heterogeneous deployment: HIFI associates filtering and non-filtering evidence with different IGs of the same AS, while score-based measurements may enter the AS through its non-ROV IGs. An IG-level ROV inference and an AS-level low score therefore need not be mutually exclusive.

The only-ROV ASes constitute stricter conflicts. For 1 of the 19 both-low cases and 4 of the 44 unopposed-low cases, HIFI's ROV inference is independently supported by Cloudflare or DP. We call the remaining 18 and 40 cases \emph{unresolved conflicts}. The corresponding disagreement ratios remain below 4\% for both HIFI models, compared with 36.05\% and 34.11\% for ROV-MI. These substantially lower ratios indicate greater agreement between HIFI's ROV inferences and the low-score reference datasets, and are consistent with HIFI's topology constraints reducing PSR-induced ambiguity when localizing ROV enforcement.

During our initial analysis, we contacted operators of 39 ASes identified as unresolved conflicts and received one response. The operator confirmed that the AS deploys ROV but exempts some peer sessions. This operational evidence illustrates how an AS can deploy ROV while score-based measurements report a low filtering rate, consistent with the possibility of heterogeneous enforcement across different ingresses.

Taken together with the ROV-positive results, Boolean provides a better overall coverage--consistency trade-off: it recovers substantially more ROV deployment and exposes 76 additional partial ASes, at the cost of a modest increase in disagreement with the low-score datasets. Thus, the following analyses focus on the inference results produced by the Boolean model.

\subsection{Identifying Candidate ROV-Enforcing Route Servers}
\label{subsec-ixp-inference}

As described in \S\ref{sec-ig-variables}, when a peer hop matches a PeeringDB record with \texttt{is\_rs\_peer} set to \emph{true}, HIFI maps it to an AS- and IXP-specific IG, $(M_k,\operatorname{IXP}(M_k,M_{k-1}))$, rather than to the ordinary peer IG $(M_k,\mathrm{Peer})$. We refer to these groups as AS--IXP IGs and write $(M_k,\operatorname{IXP}_q)$ when the observed hop traverses IXP $q$. We examine the 2,046 AS--IXP IGs excluded from the preceding analysis.

Boolean infers 1,611 of these IGs as ROV. These inferences alone do not imply that the corresponding route servers enforce ROV, because an IXP interface registered for route-server peering may also carry routes learned through bilateral sessions. To obtain stronger evidence of route-server enforcement, we compare each AS--IXP IG with the ordinary peer IG of the same AS. An AS $M_k$ supports route-server ROV at IXP $q$ if $(M_k,\operatorname{IXP}_q)$ is inferred as ROV while $(M_k,\mathrm{Peer})$ is inferred as non-ROV. This within-AS contrast indicates that $M_k$ permits invalid routes through its ordinary peer IG but exhibits ROV filtering specifically in the context of IXP $q$.

For each IXP $q$, let $K_q$ denote the number of member ASes whose AS–IXP IG is inferred as ROV while their ordinary Peer IG is inferred as non-ROV. We identify $q$ as a candidate with an ROV-enforcing route server when $K_q \ge 2$, as cross-member agreement reduces the likelihood of coincident AS-specific filtering at the same IXP. 

Applying this definition yields 832 supporting AS–IXP pairs across 88 IXPs. Of these IXPs, 61 have $K_q\ge2$ and are identified as candidates with ROV-enforcing route servers; the remaining 27 have $K_q=1$.

\textbf{Validation against public IXP policies.} We validate our candidate route-server ROV inferences by examining official IXP policy statements. Among the 61 candidates, 44 (72.1\%) explicitly state that their route servers drop RPKI-invalid routes, including several of the world's largest IXPs, such as DE-CIX~\cite{ref-decix2020rpki}, AMS-IX~\cite{ref-amsix2024rs}, and IX.br~\cite{ref-ixbr_stats}. The remaining 17 have no such public statement, which does not imply
that their route servers do not enforce ROV.

\section{Uncovering Partial ROV Deployment}
\label{sec:partial-deployment}

We now use HIFI's Boolean inferences to examine a dimension that cannot be represented by a binary AS-level ROV label: how enforcement behavior differs across IGs within the same AS. As described in \S\ref{subsec-res-coverage}, HIFI identifies 2,668 ASes with at least one inferred IG. Among them, 772 have multiple resolved IGs, and 104 contain both an ROV IG and a non-ROV IG. We classify these 104 ASes as \emph{partial}.

\subsection{Topological Distribution}
\label{subsec:partial-topological-distribution}

We first examine the topological span of the 772 ASes with multiple resolved IGs and, within them, the 104 partial ASes. We classify ASes using the August 2025 CAIDA customer-cone snapshot: Tier-1 ASes have no providers and constitute the top-level clique; Large ISPs have customer cones of at least 5,000; Regional ISPs have customer cones of at least 500 or at least 50 direct customers, Stubs have no customers, and all remaining ASes are edge/mixed.

\begin{table}[t]
\centering
\small
\caption{Topological distribution of ASes with multiple inferred IGs and partial ASes.}
\label{tab:partial-topological-span}
\setlength{\tabcolsep}{3.2pt}
\renewcommand{\arraystretch}{1.08}
\begin{tabular}{@{}ccccccc@{}}
\toprule
ASes & Tier-1 & \makecell{Large\\ISP}
& \makecell{Regional\\ISP} & \makecell{Stub\\AS}
& \makecell{Edge/\\mixed} & Total \\
\midrule
\makecell{Multiple\\resolved IGs}
& 16 & 4 & 222 & 71 & 459 & 772 \\
\makecell{Partial\\(ratio)}
& \makecell{0\\(0.0\%)}
& \makecell{0\\(0.0\%)}
& \makecell{29\\(13.1\%)}
& \makecell{6\\(8.5\%)}
& \makecell{69\\(15.0\%)}
& \makecell{104\\(13.5\%)} \\
\bottomrule
\end{tabular}
\end{table}

As shown in Table~\ref{tab:partial-topological-span}, partial ASes occur across regional, stub, and edge/mixed networks, with most observed cases belonging to the regional and edge/mixed categories; no partial cases are observed among Tier-1 or large ISPs in our sample. The absence of observed partial cases among Tier-1 and large ISPs should not be interpreted as evidence of uniform deployment in these networks, since detecting partial ROV requires multiple resolved IGs and therefore depends on the ingress diversity available to HIFI.

Because the number of ASes with multiple resolved IGs is limited, and these ASes may still contain uncertain IGs, we do not interpret the 104 out of 772 ratio as an estimate of Internet-wide partial deployment. Nevertheless, identifying 104 ASes under this strict definition indicates that intra-AS heterogeneity in ROV enforcement is not an isolated phenomenon, with the observed cases concentrated among regional and edge/mixed ASes.

\subsection{Relationship-Level Enforcement Patterns}
\label{subsec:partial-patterns}

The 104 partial-ROV ASes exhibit diverse combinations of resolved IG states. Rather than enumerating each combination, we aggregate them into two interpretable patterns: Customer-related differences and opposing enforcement between Provider and Peer IGs. Table~\ref{tab:partial-rov-policy} summarizes these patterns, which overlap in 24 ASes and together cover all 104 partial-ROV ASes.

To understand the operational causes behind these patterns, we contacted operators of the 104 ASes initially identified as partial under the original mapping. We received five responses. All five respondents confirmed an enforcement difference consistent with the original HIFI inferences and provided explanations for their deployment choices or implementations.

\begin{table}[t]
\centering
\small
\caption{Aggregated relationship-level patterns among the 104 partial-ROV ASes.}
\label{tab:partial-rov-policy}
\setlength{\tabcolsep}{4pt}
\renewcommand{\arraystretch}{1.06}
\begin{tabular}{@{}clr@{}}
\toprule
\textbf{Pattern}
& \textbf{Enforcement direction}
& \textbf{ASes} \\
\midrule
\multirow{2}{*}{\makecell{Customer-\\related}}
& \makecell[l]{(Provider or Peer ROV) + Customer non-ROV} & 56 \\
& \makecell[l]{Customer ROV + (Provider or Peer non-ROV)} & 23 \\
\addlinespace
\multirow{2}{*}{\makecell{Provider--Peer\\opposed}}
& Provider ROV + Peer non-ROV & 26 \\
& Peer ROV + Provider non-ROV & 23 \\
\bottomrule
\end{tabular}
\end{table}

\textbf{Customer-facing non-enforcement.}
The clearest directional asymmetry involves Customer IGs. Among the 104 partial-ROV ASes, 56 have a non-ROV Customer IG and at least one ROV Provider or Peer IG, whereas 23 exhibit the reverse configuration. This asymmetry makes Customer-facing non-enforcement a prominent form of heterogeneous enforcement.

This pattern is consistent with operational practices reported in prior studies~\cite{ref-usenix23,ref-ndss24,ref-pam20} and received confirmation from three network operators in our communication. The three operators cited concerns including stale or inconsistent ROAs and delayed ROA updates following legitimate prefix delegation, which can cause legitimate customer routes to be rejected and lead to customer-visible outages and SLA violations. Thus, Customer-facing non-enforcement can reflect a deliberate operational choice to apply strict ROV filtering to provider- and peer-learned routes while handling customer routes through more conservative or manually controlled mechanisms.

\textbf{Provider--Peer inconsistencies.}
A different pattern appears between Provider and Peer IGs. We identify 49 partial-ROV ASes in which Provider and Peer IGs receive opposing states: 26 have an ROV Provider IG and a non-ROV Peer IG, whereas 23 exhibit the reverse.

Unlike customer-related enforcement differences, Provider--Peer inconsistencies show no clear directional preference, making them less suggestive of a common relationship-based policy. Two operators confirmed such discrepancies and attributed them to incremental deployment and implementation differences, respectively. One operator reported enabling ROV incrementally on a per-neighbor basis to simplify rollback and localized troubleshooting. The other attributed the inconsistent filtering behavior to a router firmware upgrade process: although full ROV enforcement was intended, specific routers remained unprotected until the operator corrected the configuration after our notification. These observations indicate that Provider--Peer inconsistencies may reflect intermediate rollout states or unintended implementation gaps rather than deliberate relationship-based policies.

\textbf{Implications.}
Partial ROV deployment therefore does not follow a single universal policy: different patterns point to different operational origins of ROV heterogeneity. Customer-related enforcement differences exhibit a clear directional bias and are consistent with deliberate caution in automatically rejecting customer routes, whereas Provider--Peer inconsistencies are more consistent with incremental deployment or implementation gaps.

Despite these different operational origins, both forms of heterogeneous deployment have the same security consequence: an AS that enforces ROV on some IGs can still admit an invalid route through another. ROV enforcement therefore cannot always be represented by a single AS-wide binary state. Its security effect depends not only on whether an AS deploys ROV, but also on the IGs on which filtering is enforced. In \S\ref{sec-simulation}, we quantify how these localized enforcement gaps affect the global containment of invalid announcements.

\section{Security Impact of ROV Enforcement Gaps}
\label{sec-simulation}

Prior security analyses of ROV commonly assign a single enforcement state to each AS~\cite{ref-ndss26,ref-isncc24}. HIFI reveals the limitation of this abstraction: an AS may enforce ROV on some IGs while permitting invalid routes on other IGs. In this section we study the security exposure produced by intra-AS heterogeneity through simulation and examine which inferred ROV gaps have the greatest propagation impact.

\vspace{0.5\baselineskip}
\noindent\textbf{Simulation setup.}
We implement a lightweight breadth-first search (BFS)-based simulator on a directed AS-level topology constructed from CAIDA AS-relationship data~\cite{ref-as-rel}. Each AS link is represented by two directed edges, and an edge is removed if the receiving AS enforces ROV on the corresponding IG. For each AS in turn as the invalid origin, we simulate announcement propagation over the remaining topology under Gao--Rexford export rules: routes learned from customers are exported to all neighbors, whereas routes learned from peers or providers are exported only to customers. BFS tracks the incoming relationship at each AS to determine its export behavior. Since each simulation considers a single invalid announcement, we model its reachability rather than competing-route selection or best-path tie-breaking.

To isolate the effect of intra-AS heterogeneity inferred by HIFI, we compare two deployment models. In both models, only-ROV ASes are assumed to enforce ROV on all IGs, whereas only-non-ROV ASes and ASes without any IG inference are treated as non-ROV throughout. For the 104 partial-ROV ASes, \emph{HIFI-partial} preserves the 109 resolved non-ROV IGs while optimistically treating all unresolved IGs as ROV. \emph{AS-uniform} is identical except that these 109 IGs are also assumed to enforce ROV. Thus, the two models differ only in whether the intra-AS enforcement gaps directly identified by HIFI are preserved.

These common assumptions are not intended to reconstruct the unknown states of unresolved IGs. Instead, they are deliberately held identical between the two models so that the comparison isolates the marginal effect of the 109 non-ROV IGs directly identified within partial ASes. The resulting difference should therefore be interpreted as the propagation impact of these observed enforcement gaps under the stated simulation assumptions, rather than as an estimate of total Internet-wide ROV protection.

For an invalid origin $o$, let $R_{\mathrm{partial}}(o)$ and $R_{\mathrm{uniform}}(o)$ denote the sets of ASes reached by the invalid announcement under the two models, respectively. We define the additional exposure caused by intra-AS heterogeneity as

\[
\Delta(o)=
\left|
R_{\mathrm{partial}}(o)
\setminus
R_{\mathrm{uniform}}(o)
\right|.
\]

We verify that $R_{\mathrm{uniform}}(o)\setminus R_{\mathrm{partial}}(o)=\emptyset$ for every origin, so $\Delta(o)$ captures the entire difference between the two reachability sets.

\begin{figure}[t]
\centering
\includegraphics[width=.8\linewidth]{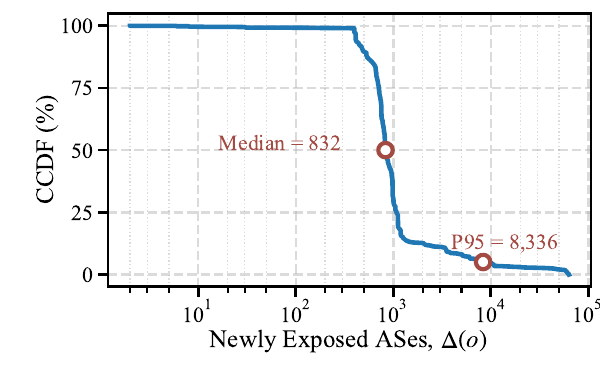}
\caption{CCDF of additional exposure among origins with $\Delta(o)>0$.}
\label{fig:security-exposure}
\end{figure}

\vspace{0.5\baselineskip}
\noindent\textbf{Propagation impact of intra-AS heterogeneity.}
Fig.~\ref{fig:security-exposure} shows the CCDF of $\Delta(o)$ conditioned on $\Delta(o)>0$. Among the 78,139 simulated invalid origins, 65,018 (83.2\%) expose at least one additional AS under HIFI-partial. For these affected origins, the median additional exposure is 832 ASes, increasing to 8,336 at the 95th percentile; the maximum reaches 63,872 ASes. Across all origins, HIFI-inferred partial deployment produces 186 million additional origin--destination exposure pairs under our simulation assumptions.

Under our simulation model, these results show that intra-AS ROV heterogeneity is not merely a local deployment detail: non-enforcing IGs within a relatively small set of partial-ROV ASes can alter invalid-route propagation at Internet scale.
Under this controlled counterfactual, treating the partial ASes as uniformly enforcing can substantially overestimate invalid-route containment.

\vspace{0.5\baselineskip}
\noindent\textbf{Security leverage of individual ROV gaps.}
We next isolate the impact of each resolved non-ROV IG. Starting from
AS-uniform, we restore one non-ROV gap $g$ at a time while keeping the other 108 gaps ROV-enforcing. Let $R_g(o)$ denote the resulting infection set. We define the security leverage of $g$ as

\[
L(g)=
\sum_o
\left|
R_g(o)\setminus R_{\mathrm{uniform}}(o)
\right|,
\]

\noindent i.e., the cumulative number of additional origin--destination
exposures caused by this single gap.

\begin{figure}[t]
\centering
\includegraphics[width=.8\linewidth]{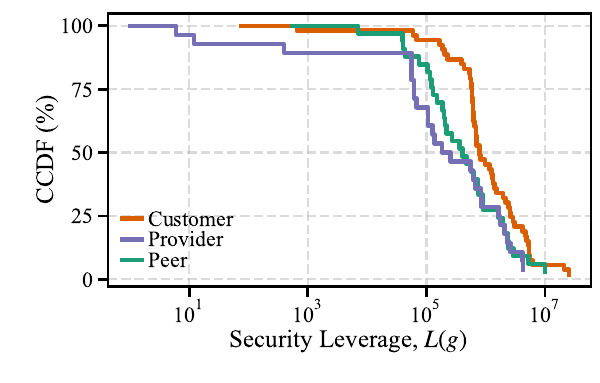}
\caption{Security impact of ROV enforcement gaps. Reported aggregate statistics include all origins and gaps.}
\label{fig:gap-leverage}
\end{figure}

Fig.~\ref{fig:gap-leverage} shows that Customer-facing gaps generally exhibit higher security leverage than Peer- and Provider-facing gaps. Quantitatively, their median $L(g)$ is $777{,}235$, compared with $364{,}952$ for Peer gaps and $137{,}217$ for Provider gaps. Further decomposition shows that Customer gaps affect fewer origin scenarios but cause substantially larger additional propagation once triggered, consistent with the high preference and broad export scope of customer-learned routes under the Gao--Rexford model.

\vspace{0.5\baselineskip}
\noindent\textbf{Highly concentrated security leverage.}
The impact is highly uneven across individual gaps. The five highest-leverage gaps account for 36.3\% of the total single-gap security leverage, the top ten for 50.3\%, and the top twenty for 67.9\%. Moreover, eight of the ten highest-leverage gaps are Customer-facing, showing that a small number of gaps---predominantly Customer-facing ones---drive a disproportionate share of the security impact.

This concentration is particularly notable in light of our operational finding that Customer-facing exemptions are the most prominent directional form of partial deployment (\S\ref{subsec:partial-patterns}). While operators are often more concerned about preserving customer connectivity, our security analysis reveals the other side of this operational choice: once an invalid route is admitted through such a gap, Customer-facing gaps exhibit substantially greater propagation impact
than Peer- and Provider-facing gaps.

\section{Conclusion}

We present HIFI, a framework for inferring ROV enforcement at the IG level. By transforming diverse ingress-path observations into topology-constrained filtering evidence and applying error-tolerant Boolean tomography, HIFI produces resolved IG-level inferences across 2,668 ASes and identifies 104 partial-ROV ASes, showing that intra-AS ROV heterogeneity is not an isolated phenomenon. These ASes exhibit distinct enforcement patterns, while operator feedback illustrates that such heterogeneity can arise from both deliberate policy choices and unintended deployment gaps.

Our simulations further show that the 109 inferred enforcement gaps in these 104 partial-ROV ASes can substantially increase global invalid-route propagation. These findings demonstrate that ROV deployment cannot always be faithfully represented by a single AS-wide state: understanding its security benefits requires knowing not only which ASes deploy ROV, but also where within those ASes enforcement gaps remain.

\section*{Ethics Considerations}

Our measurements do not inject, modify, or manipulate BGP announcements. HIFI relies on publicly observable in-the-wild invalid routes and public BGP data, and does not alter routing behavior or create additional invalid announcements. Our active measurements use RIPE Atlas traceroutes toward publicly routed prefixes and strictly comply with RIPE Atlas's credit and measurement constraints. Nmap is used only during target selection to identify responsive addresses, without service enumeration or vulnerability probing.

We contacted network operators only to validate inferred ROV behavior and understand its operational causes. Without explicit permission from the operators, we do not disclose their AS numbers or other identifying information, and report their feedback only in aggregated or anonymized form.

% conference papers do not normally have an appendix

% use section* for acknowledgment
%\section*{Acknowledgment}
\bibliographystyle{plain}
\bibliography{refs}

%The authors would like to thank...

% trigger a \newpage just before the given reference
% number - used to balance the columns on the last page
% adjust value as needed - may need to be readjusted if
% the document is modified later
%\IEEEtriggeratref{8}
% The "triggered" command can be changed if desired:
%\IEEEtriggercmd{\enlargethispage{-5in}}

% references section

% can use a bibliography generated by BibTeX as a .bbl file
% BibTeX documentation can be easily obtained at:
% http://mirror.ctan.org/biblio/bibtex/contrib/doc/
% The IEEEtran BibTeX style support page is at:
% http://www.michaelshell.org/tex/ieeetran/bibtex/
%\bibliographystyle{IEEEtran}
% argument is your BibTeX string definitions and bibliography database(s)
%\bibliography{IEEEabrv,../bib/paper}
%
% <OR> manually copy in the resultant .bbl file
% set second argument of \begin to the number of references
% (used to reserve space for the reference number labels box)

% that's all folks
\end{document}